\documentclass[10pt]{article}
\usepackage[preprint]{tmlr}
\usepackage{amsmath,amsfonts,bm}

\def\eqref#1{equation~\ref{#1}}
\def\1{\bm{1}}

\DeclareMathAlphabet{\mathsfit}{\encodingdefault}{\sfdefault}{m}{sl}
\SetMathAlphabet{\mathsfit}{bold}{\encodingdefault}{\sfdefault}{bx}{n}

\usepackage{hyperref}
\usepackage{url}
\usepackage{graphicx}
\usepackage{booktabs}
\usepackage{float}

\title{Why Better Forces Can Mean Worse Structures in Fine-Tuned Interatomic Potentials}

\author{\name Shrish Goel \email sgoel2@caltech.edu \\
      \addr California Institute of Technology
      \AND
      \name Stephen A. Adeoye \email adeoye.adehbola@gmail.com \\
      \addr TakaHuman
      \AND
      \name Tridip Das \email tdas@eng.famu.fsu.edu \\
      \addr FAMU-FSU College of Engineering,
Tallahassee, FL 32310-6046, USA}

\def\month{MM}
\def\year{YYYY} 
\def\openreview{\url{https://openreview.net/forum?id=XXXX}}

\begin{document}

\maketitle

\begin{abstract}
Foundation machine-learning interatomic potentials are routinely fine-tuned on small
density functional theory (DFT) datasets and judged by force error. Fine-tuning can lower
this error and still move relaxed structures further from DFT. We study why this happens
and whether changes in training can reduce it. We fine-tune two foundation potentials,
Orb-v3 and SevenNet, on interfaces between hexagonal boron nitride and a siloxane and
test them on eight structures left out of training. Fine-tuning lowers the force error at
the DFT minimum on all eight. Yet when the models relax these minima, fine-tuned Orb-v3
moves the atoms further than its stock version on seven of them, and its mean displacement
rises from 0.26 to 0.46~\AA. SevenNet moves further on three and less on five. Using DFT
Hessians, we split force error and displacement into vibrational modes. In fine-tuned
Orb-v3, modes below 50~cm$^{-1}$ hold less than 2\% of the squared force error at the
minimum but over 90\% of the squared displacement. Cancelling the force error along these
soft modes removes 75 to 91\% of the displacement on the four structures where this test
finishes, while cancelling all the other force error removes at most about half. We then
test three remedies. Weighting force errors by the inverse DFT Hessian helps on some
structures but is unstable between seeds on one. Matching the curvature along soft modes
removes two spurious unstable modes from SevenNet on one structure and lowers its
displacement there from 0.61 to 0.38~\AA, but raises it on three training structures.
Averaging with the stock weights trades force accuracy for smaller displacement. No remedy
is reliable. We recommend reporting relaxation error alongside force error.
\end{abstract}

\section{Introduction}

Machine-learning interatomic potentials (MLIPs) trained on large databases
of density functional theory (DFT) calculations now cover most of the
periodic table with a single set of weights
\citep{chen2022m3gnet, deng2023chgnet, batatia2023foundation,
barroso2024omat24}. These foundation potentials are rarely accurate enough
for a specific system out of the box, so the common practice is to
fine-tune them on a small number of DFT calculations for the system of
interest \citep{kaur2025finetuning, radova2025finetuning}. Tens to a few hundred
labelled structures are often reported to be sufficient, which makes
fine-tuning attractive whenever DFT data is expensive.

The success of fine-tuning is almost always reported as a reduction in
force and energy error on held-out configurations. Practitioners, however,
do not use a potential to predict forces on a fixed test set. They use it
to relax structures, to run molecular dynamics, and to compute vibrational
properties. Earlier work has shown that force error is an unreliable guide
to these uses. Models with similar force error can differ sharply in
simulation stability \citep{stocker2022robust, fu2023forces}, and
foundation potentials systematically underestimate the curvature of the
potential energy surface in a way that aggregate force metrics do not
reveal \citep{deng2025softening}. Benchmarks have responded by adding
task-based measures such as structure stability and phonon properties
\citep{riebesell2025matbench, loew2025phonons, pota2024thermal}. Fine-tuning has
the same gap. \citet{tang2026deployment} recently found that fine-tuning can lower force
error on some classes of crystals and still move their relaxed structures further from DFT. What
remains unclear is which part of the error causes this, and whether simple changes in
training can reduce it. Those are the questions we address.

We study these questions on interfaces between hexagonal boron nitride and a
siloxane polymer. We fine-tune two foundation potentials, Orb-v3
\citep{rhodes2025orbv3} and SevenNet \citep{park2024sevennet}, on DFT data from
four structures and evaluate them on four structures that were never seen in
training. We then repeat the training four times, each time leaving out one of the
four training structures and testing on it, which gives eight unseen structures in
total. We also evaluate five stock foundation potentials
\citep{batatia2023foundation, park2024sevennet, bochkarev2024grace,
rhodes2025orbv3, wood2025uma}. We relax each DFT minimum again with the model
and measure how far the atoms move. We refer to this distance as drift. On the
two test structures with a DFT Hessian we also score forces, curvature,
vibrational frequencies, and third-order response.

Fine-tuning lowers the force and frequency errors of both models. For Orb-v3, relative force error
falls from 0.24 to below 0.10 and mean frequency error falls from about 14 to
between 3 and 4~cm$^{-1}$ on these two structures, better than every stock model we
tested. For both potentials, the residual force at the DFT minimum falls on all eight
unseen structures. Drift does not follow. Fine-tuned Orb-v3 drifts further than its
stock version on seven of the eight, and its mean drift rises from 0.26 to 0.46~\AA.
SevenNet drifts further on three and less on five.

The drift is concentrated in soft vibrational modes. On the six structures with a
DFT Hessian, modes below 50~cm$^{-1}$ hold less than 2\% of the squared residual force
of fine-tuned Orb-v3 but over 90\% of its squared drift. A force loss therefore gives
them almost no weight. To test whether the force error along these modes causes the
drift, we cancel it with a small constant force and relax again. On one test structure,
drift falls from 0.41 to 0.04~\AA. Cancelling the rest of the force error instead, which
is about seven times larger, leaves drift at 0.40~\AA.

We then test two losses that target soft modes directly. The first weights
force errors near the DFT minimum by the inverse DFT Hessian, so that each error
counts by the displacement it would cause. It lowers the drift of Orb-v3 on two of the
four test structures, while giving the same frames more weight without the Hessian does
not. On a third structure, however, its result varies strongly between seeds. The second
loss matches the curvature along soft DFT modes. It addresses a different failure, in
which SevenNet predicts unstable modes at a stable DFT minimum. Combined with Hessian
supervision, it removes both unstable modes from one test structure and lowers the drift
there from 0.61 to 0.38~\AA, but it raises drift on three of the four training structures.
We also test averaging the fine-tuned weights with the stock weights, which gives up some
force accuracy for smaller drift on most structures. None of these is a reliable fix.

Our contributions are as follows.
\begin{itemize}
    \item We show on eight unseen interface structures that fine-tuning lowers force
    error everywhere but increases the drift of Orb-v3 on seven of them. For SevenNet the
    effect on drift is mixed.
    \item We measure which vibrational modes carry force error and which carry drift, and we
    test the cause by cancelling one part of the force error at a time. For fine-tuned
    Orb-v3, the small error along soft modes accounts for most of the drift on all four
    structures where this test finishes.
    \item We propose two losses that target soft modes, one for the residual force and one
    for the curvature. We show with controls and repeated seeds where each one helps and
    where it does not.
    \item We show that a relaxation stopped at 0.005~eV/\AA\ can end far from the minimum of
    the model and can change which model looks better.
\end{itemize}

\section{Related Work}
\label{sec:related}

\paragraph{Fine-tuning foundation potentials.}
Fine-tuning can reach high accuracy on a target system with little data
\citep{kaur2025finetuning, radova2025finetuning}, and it can correct the
underestimated curvature that many foundation potentials share
\citep{deng2025softening}. Its best-known cost is forgetting, where a model loses
accuracy on the wider chemistry it was pretrained on. Proposed remedies include
replaying pretraining data, penalising changes to important weights, freezing
layers, and low-rank updates \citep{radova2025finetuning, kim2025reewc,
tompa2026finetuning, grandel2026targeted}. In a comparison of these strategies,
\citet{tompa2026finetuning} find that replay better preserves the accuracy and robustness of the pretrained model. We do not compare against these strategies. This literature mostly asks what a model loses on other materials. We stay within one family of materials and ask what fine-tuning does to the relaxed structures of unseen members of that family.

\paragraph{Force error and downstream quality.}
Force error is known to be an incomplete measure of a potential. It does not track
the stability of molecular dynamics or the observables computed from it
\citep{stocker2022robust, fu2023forces}, and models with accurate forces near
equilibrium can still give poor phonons \citep{loew2025phonons}. The same gap
appears after fine-tuning. \citet{grandel2026targeted} fine-tune one model per
material and find that models with similar phonon error can disagree on whether a
structure is stable. \citet{dramko2025worse} train potentials by backpropagating through entire relaxations and obtain better relaxed structures while force error rises, which shows that the two errors can be traded against each other.

Closest to our work, \citet{tang2026deployment} fine-tune NEP89 and MatterSim on several classes of inorganic crystals and relax the DFT structures with each model. Force error falls in every class, yet for lithium battery materials and halide perovskites both models end further from the DFT structure than before fine-tuning. For a refractory alloy the mean displacement falls instead. They suggest that small errors along soft directions are responsible but do not test this. We study a different kind of system, with different models, repeated training seeds, and a fixed cell. We see the same effect for Orb-v3 and a mixed one for SevenNet. Our focus is the cause and possible remedies. We use DFT Hessians to measure how much of the displacement comes from each vibrational mode, we cancel parts of the force error to test which part causes it, and we test training losses and weight averaging designed to reduce it.

\paragraph{Errors in curvature.}
Foundation potentials can also get the sign of the curvature wrong.
\citet{liu2026topology} test three of them against DFT at relaxed geometries and find that
most of the directions with negative curvature in the model have positive curvature in DFT. We see
this kind of error in SevenNet, both before and after fine-tuning, and we test a loss that
targets it.

\paragraph{Training on curvature.}
Several methods add second derivatives to the training target. Hessians have been
used to distil large models into small ones \citep{amin2025distilling}, to improve
transition state searches \citep{cui2025horm}, and to correct phonons
\citep{koker2026pft}. The cost is kept low by sampling a few Hessian rows or columns \citep{cui2025horm, koker2026pft} or by using products of the Hessian with random vectors \citep{rodriguez2026projected}. Our Hessian loss follows this work and is not itself new. We differ in what we ask of it. These studies target the curvature, whereas the position of a minimum also depends on the residual force along soft directions. Our curvature loss is also a Hessian-vector product, but its directions are the soft vibrational modes of the DFT structure instead of single coordinates or random vectors.

\paragraph{Losses aimed at the relaxed structure.}
Training through a relaxation targets the final structure directly
\citep{dramko2025worse}, but every update requires running the relaxation. Our soft loss is a cheaper, local version of the same idea. It uses the DFT Hessian to convert a force error into the displacement that error would cause, so it needs no relaxation during training. The approximation holds only near a minimum, which is why we apply it only to frames close to one. \citet{tang2026deployment} suggest a complementary step, which is to include relaxation error when choosing a checkpoint.

\paragraph{Weight averaging.}
Interpolating between pretrained and fine-tuned weights makes image classifiers more robust to distribution shift \citep{wortsman2022robust}, and averaging several fine-tuned models can improve accuracy further \citep{wortsman2022soups}. We test  whether the first approach also limits the movement of relaxed structures. It needs no extra training and no access to the pretraining data.

\section{Methods}
\label{sec:methods}

\subsection{Data}
\label{sec:data}

All structures are periodic interfaces between hexagonal boron nitride and a
siloxane. Table~\ref{tab:data} lists the four training and four test structures.
No test structure, and no frame from one, is used in training. S07 contains six more nitrogen than boron atoms. In all other structures the two numbers are equal.

\begin{table}[H]
\centering
\caption{Training and test structures. Path frames are relaxation and molecular
dynamics steps, of which every tenth is used. Hessian columns are counted as
$3N$ for $N$ atoms.}
\label{tab:data}
\resizebox{\textwidth}{!}{%
\begin{tabular}{llcccccc}
\toprule
 & Composition & Atoms & Cell (\AA) & $k$-mesh & Rattles & Path frames used & Hessian columns \\
\midrule
\multicolumn{8}{l}{\textit{Training}} \\
S05 & C$_{12}$H$_{62}$B$_{42}$N$_{42}$O$_7$Si$_6$ & 171 & $13.05 \times 35.00 \times 7.80$ & $\Gamma$ & 20 & 238 & 513 \\
S07 & C$_{12}$H$_{68}$B$_{42}$N$_{48}$O$_7$Si$_6$ & 183 & $13.05 \times 35.00 \times 7.80$ & $\Gamma$ & 20 & 176 & 549 \\
S14 & C$_{24}$H$_{76}$B$_{72}$N$_{72}$O$_{14}$Si$_{12}$ & 270 & $13.05 \times 10.05 \times 40.41$ & $\Gamma$ & 20 & 413 & 810 \\
VB & C$_{12}$H$_{38}$B$_{72}$N$_{72}$O$_7$Si$_6$ & 207 & $13.05 \times 21.09 \times 10.05$ & $\Gamma$ & 20 & 187 & 621 \\
\midrule
\multicolumn{8}{l}{\textit{Test}} \\
T01 & C$_{14}$H$_{52}$B$_{28}$N$_{28}$O$_6$Si$_3$ & 131 & $8.70 \times 35.00 \times 7.80$ & $4 \times 1 \times 4$ & 20 & -- & 393 \\
T10 & C$_4$H$_{22}$B$_{14}$N$_{14}$O$_3$Si$_2$ & 59 & $4.35 \times 35.00 \times 7.80$ & $7 \times 1 \times 4$ & 20 & -- & 177 \\
T11 & C$_4$H$_{30}$B$_{28}$N$_{28}$O$_3$Si$_2$ & 95 & $8.70 \times 24.00 \times 7.80$ & $4 \times 1 \times 4$ & -- & -- & -- \\
T15 & C$_4$H$_{34}$B$_{14}$N$_{14}$O$_3$Si$_2$ & 71 & $8.70 \times 24.00 \times 7.80$ & $4 \times 1 \times 4$ & -- & -- & -- \\
\bottomrule
\end{tabular}}
\end{table}

\paragraph{DFT calculations.}
We use Quantum ESPRESSO 7.6 \citep{giannozzi2009qe, giannozzi2017qe} with the
PBE functional \citep{perdew1996pbe} and D3(BJ) dispersion including the
three-body term \citep{grimme2010d3, grimme2011bj}. Pseudopotentials are from the
JTH library for B \citep{jollet2014jth}, GBRV for C, H, and N
\citep{garrity2014gbrv}, and PSLibrary for O and Si \citep{dalcorso2014psl}. The
wavefunction and charge density cutoffs are 60 and 540~Ry. Reference structures
are relaxed at fixed cell until every force component is below
$10^{-5}$~Ry/bohr ($2.6 \times 10^{-4}$~eV/\AA).

\paragraph{Frames.}
Each training structure contributes its relaxed geometry, 20 randomly perturbed
geometries (rattles), and frames from its relaxation path. S05 and VB also
contribute about 1~ps of constant-energy molecular dynamics at a mean temperature
near 150~K. Rattles have a root-mean-square displacement of 0.015 to 0.020~\AA\
from the relaxed geometry. The rattles of VB are an exception. They were
generated from an earlier geometry that lies 0.62~\AA\ from the final minimum, so
we use them for the force loss but not for the losses defined near a minimum. Two
rattles per structure are held out for validation, which leaves 1090 training
frames.

\paragraph{Hessians.}
DFT Hessians are computed by central differences, moving each atom by
$\pm 0.01$~\AA\ along each axis. They are available for all training structures
and for T01 and T10.

\paragraph{Brillouin zone sampling.}
Training labels use the $\Gamma$ point only, while test references use the
meshes in Table~\ref{tab:data}. We measured the resulting label error by
recomputing the forces of each relaxed training structure with a denser mesh. The
root-mean-square change per force component is 0.006, 0.011, 0.018, and
0.021~eV/\AA\ for S05, S07, S14, and VB. We return to the effect of this error in
Section~\ref{sec:limitations}.

\subsection{Models and training}
\label{sec:training}

We fine-tune Orb-v3 (conservative, unlimited neighbours, OMat24)
\citep{rhodes2025orbv3} and SevenNet-MF-ompa with its OMat24 head
\citep{park2024sevennet, kim2025multifidelity}. Both were pretrained without dispersion. We therefore
subtract D3 from the DFT labels before training and add it back, with the
three-body term, whenever a model is evaluated. Models are trained on forces and, where stated, on Hessians. No energies are used. The stock MACE-OMAT-0,
GRACE-2L-OMAT, and UMA-s-1.2.1 models are evaluated with the same D3 correction.

All weights are trained for 2000 steps with AdamW \citep{loshchilov2019adamw}, no
weight decay, gradient norm clipping at 1, and a one-cycle learning rate schedule
that peaks after 5\% of the steps. The peak learning rate is $2 \times 10^{-5}$ for
Orb-v3 and $2 \times 10^{-4}$ for SevenNet. We raised it for SevenNet because its
validation error was still falling at the end of training with the lower value.
Each step draws two frames for the force loss. If the Hessian loss is used, it also draws two Hessian columns, and if the curvature loss is used, it also draws two
vibrational modes. The soft loss is added whenever a drawn frame is one of the 58 it
applies to (Section~\ref{sec:losses}). Items are drawn at random without repeats until all have been used. We keep the checkpoint with the lowest
force error on the validation frames, measured every 100 steps. This choice takes no
account of relaxed structures. Results marked with three seeds
repeat training with a different data order and validation split from the same
pretrained weights.

\subsection{Losses}
\label{sec:losses}

The training objective is
\begin{equation}
\mathcal{L} = \mathcal{L}_F + w_H \mathcal{L}_H + w_S \mathcal{L}_S
 + w_C \mathcal{L}_C .
\end{equation}
Below, $\langle \cdot \rangle$ is the mean over force components, $\Delta F =
F_\theta - F$ is the error of the model force $F_\theta$ against the label $F$, and
$H$ is the DFT Hessian with mass matrix $M$ and mass-weighted eigendecomposition
$M^{-1/2} H M^{-1/2} = V \Lambda V^\top$.

\paragraph{Force and Hessian losses.}
The force loss is $\mathcal{L}_F = \langle \Delta F^2 \rangle / \sigma_F$, where
$\sigma_F$ is the mean squared label over the training frames. The Hessian loss
$\mathcal{L}_H$ has the same form for single columns of the Hessian. The model
column is obtained from forces by the same central difference as in DFT, so no
second derivatives of the network are needed.

\paragraph{Soft loss.}
To first order, a force error $\Delta F$ at a minimum moves the atoms by
$H^{-1} \Delta F$. The same error therefore matters far more along a soft mode than
along a stiff one. The soft loss penalises this displacement,
\begin{equation}
\mathcal{L}_S = \frac{\langle (A \, \Delta F)^2 \rangle}{\sigma_S},
\qquad
A = M^{-1/2} V \, \max(\Lambda, \lambda_{50})^{-1} \, V^\top M^{-1/2},
\label{eq:soft}
\end{equation}
where $\sigma_S$ is the mean of $\langle (A F)^2 \rangle$ over the frames used. The
matrix $A$ is the inverse Hessian with every eigenvalue below $\lambda_{50}$ raised
to $\lambda_{50}$, the eigenvalue of a 50~cm$^{-1}$ mode. This keeps the softest
modes, where the finite-difference Hessian is least reliable, from dominating. The
loss is applied to 58 training frames, namely the four relaxed geometries and the 54
training rattles of S05, S07, and S14. In all of them, every coordinate is within
0.1~\AA\ of the relaxed geometry. Another 96 path frames in the training set are also within 0.1~\AA\ of a minimum. They are
used for the force loss but not for the soft loss.

As a control, we add a second force loss on the same 58 frames with the same
weight but without $A$. We call this near-minimum weighting. It separates the
effect of the Hessian from the effect of giving these frames more weight.

\paragraph{Curvature loss.}
The soft loss acts on forces and does not constrain curvature directly. A model
can have a small force at the DFT minimum and still curve downwards there, which
makes the minimum unstable. For a DFT mode with frequency $\nu$ and unit
displacement direction $d$, we compare how the forces change along $d$,
\begin{equation}
\mathcal{L}_C = \frac{\langle (H_\theta d - H d)^2 \rangle}
{\langle (H d)^2 \rangle \, \max(1, (\nu_{20}/\nu)^4)},
\qquad
H_\theta d = -\frac{F_\theta(x_0 + s d) - F_\theta(x_0 - s d)}{2s},
\label{eq:curv}
\end{equation}
where $x_0$ is the relaxed geometry, $s = 0.01$~\AA, and $\nu_{20} =
20$~cm$^{-1}$. The D3 contribution is removed from $Hd$. Dividing by $\langle (Hd)^2
\rangle$ makes the error relative, so soft modes count as much as stiff ones. Modes
below 20~cm$^{-1}$ are scored on the scale of a 20~cm$^{-1}$ mode. We use the 328
training modes between 5 and 200~cm$^{-1}$. The full vector is compared, so the loss
also penalises coupling between modes that DFT keeps separate.

\paragraph{Weights.}
We use $w_S = 10$ and $w_C = 0.1$. The Hessian weight is $w_H = 1$, or $w_H = 30$ in
combination with the curvature loss, which otherwise degrades the stiff modes. We
had no separate set of relaxed structures for tuning, so these values were chosen
from a small number of trial runs that included results on the test structures. Those runs
stopped each relaxation at a looser limit of 0.005~eV/\AA.
Table~\ref{tab:ablation} and Appendix~\ref{app:trials} report other settings we tried.

\paragraph{Weight averaging.}
We also evaluate models whose weights are $(1 - \alpha)\,\theta_{\text{stock}} +
\alpha\,\theta_{\text{tuned}}$ \citep{wortsman2022robust}. We fixed $\alpha = 0.5$ as
the main comparison before evaluating any averaged model.

\subsection{Evaluation}
\label{sec:evaluation}

\paragraph{Relaxation drift.}
We start from the DFT minimum and relax the atoms with the model at fixed cell,
using BFGS in ASE \citep{larsen2017ase} until the largest force on any atom is below 0.00025~eV/\AA. This is about as tight as the limit of the DFT relaxations. Drift is
\begin{equation}
\text{drift} = \Big( \frac{1}{N} \sum_{i=1}^{N} \| u_i - \bar{u} \|^2 \Big)^{1/2},
\end{equation}
where $u_i$ is the displacement of atom $i$ and $\bar{u}$ is the mean displacement,
which removes rigid shifts. A model that reproduces the DFT minimum has zero drift.
Every relaxation reached this limit, except some in the cancelling test described below.

\paragraph{Leaving out one training structure.}
To test on more unseen structures, we repeat the force-only training four times. Each time
we leave out one of S05, S07, S14, and VB, train on the other three, and evaluate only on
the one left out. We use three seeds for Orb-v3 and one for SevenNet. The structure left
out has the same $\Gamma$-point labels as the training data, so this test is free of the
sampling mismatch described in Section~\ref{sec:data}.

\paragraph{Forces, Hessians, and frequencies.}
Force error is the root-mean-square error on the 20 rattles of a test or left-out structure
divided by the root-mean-square DFT force. Model Hessians are computed at the DFT
minimum with the same central differences as in DFT. Both Hessians are symmetrised
and corrected to satisfy the acoustic sum rule. Frequency error is the mean
absolute difference between the two sets of frequencies after sorting each. A mode is
counted as unstable if its frequency is below $-1$~cm$^{-1}$, where a negative value
denotes an imaginary frequency. Third-order response is measured by $\tfrac{1}{2}(F_+
+ F_-) - F_0$ from the same displacements, for atom pairs within 3~\AA.

\paragraph{Mode-resolved analysis.}
Let $r$ be the model force at the DFT minimum, which we call the residual force. The
part of $r$ carried by a set $B$ of DFT modes is
\begin{equation}
r_B = M^{1/2} V_B V_B^\top M^{-1/2} r ,
\end{equation}
where $V_B$ holds the modes in $B$. The corresponding part of the relaxation
displacement is $u_B = M^{-1/2} V_B V_B^\top M^{1/2} u$. We report
root-mean-square values per atom and exclude the three rigid translations. We also report
the harmonic estimate $H^{-1} r$, which is the displacement the residual force would cause
if the model had the same curvature as DFT. It leaves out modes below 10~cm$^{-1}$. This
analysis needs a DFT Hessian and is therefore limited to T01, T10, and the four training
structures.

\paragraph{Cancelling part of the force error.}
To test which part of the residual force causes the drift, we split it into a soft part
$r_{\text{soft}}$, carried by the DFT modes below 50~cm$^{-1}$, and a stiff part
$r_{\text{stiff}} = r - r_{\text{soft}}$. We add the constant force $-r_{\text{soft}}$ to the
model and relax from the DFT minimum again. In a second run we add $-r_{\text{stiff}}$
instead. If the soft part causes the drift, the first correction should remove it and the
second should not. Because the added force stays constant, the correction is exact only at
the DFT minimum. We stop a run if the drift passes 2~\AA.

\section{Results}
\label{sec:results}

\subsection{Fine-tuning improves forces but not relaxed structures}
\label{sec:res-finetune}

\begin{table}[t]
\centering
\caption{Fine-tuning results. Drift is the RMS displacement of the atoms when the model relaxes the DFT minimum. Force error, frequency error and unstable modes are given for T01 / T10, the two test structures with a DFT Hessian. Values are mean $\pm$ standard deviation over seeds. The number after Hessian is its loss weight. The soft loss has weight 10 and the curvature loss 0.1.}
\label{tab:main}
\resizebox{\textwidth}{!}{%
\begin{tabular}{lccccccccc}
\toprule
 & & \multicolumn{5}{c}{Drift (\AA) $\downarrow$} & Force error & Freq.\ MAE & Unstable \\
\cmidrule(lr){3-7}
Model & Seeds & T01 & T10 & T11 & T15 & Mean & (rel.) & (cm$^{-1}$) & modes \\
\midrule
Orb-v3, stock & -- & 0.393 & 0.129 & 0.126 & 0.091 & 0.185 & 0.244 / 0.233 & 13.8 / 14.7 & 0 / 0 \\
Orb-v3, forces only & 3 & 0.450\,$\pm$\,0.010 & 0.406\,$\pm$\,0.004 & 0.226\,$\pm$\,0.002 & 0.560\,$\pm$\,0.008 & 0.411\,$\pm$\,0.005 & 0.095 / 0.071 & 3.3 / 3.6 & 0 / 0 \\
Orb-v3, forces only, without S07 & 3 & 0.336\,$\pm$\,0.001 & 0.378\,$\pm$\,0.000 & 0.199\,$\pm$\,0.003 & 0.497\,$\pm$\,0.002 & 0.352\,$\pm$\,0.001 & 0.095 / 0.069 & 3.1 / 3.4 & 0 / 0 \\
Orb-v3, + Hessian (1) & 3 & 0.247\,$\pm$\,0.005 & 0.409\,$\pm$\,0.006 & 0.226\,$\pm$\,0.001 & 0.564\,$\pm$\,0.002 & 0.362\,$\pm$\,0.002 & 0.095 / 0.069 & 3.2 / 3.2 & 0 / 0 \\
Orb-v3, + near-minimum weight & 3 & 0.459\,$\pm$\,0.012 & 0.410\,$\pm$\,0.002 & 0.225\,$\pm$\,0.001 & 0.556\,$\pm$\,0.006 & 0.413\,$\pm$\,0.005 & 0.096 / 0.073 & 3.3 / 3.6 & 0 / 0 \\
Orb-v3, + soft loss & 3 & 0.867\,$\pm$\,0.542 & 0.396\,$\pm$\,0.022 & 0.147\,$\pm$\,0.006 & 0.450\,$\pm$\,0.041 & 0.465\,$\pm$\,0.126 & 0.102 / 0.081 & 3.6 / 4.6 & 0 / 0 \\
Orb-v3, + Hessian (1) + soft loss & 3 & 0.524\,$\pm$\,0.461 & 0.401\,$\pm$\,0.002 & 0.161\,$\pm$\,0.008 & 0.448\,$\pm$\,0.012 & 0.383\,$\pm$\,0.113 & 0.102 / 0.079 & 3.4 / 4.0 & 0 / 0 \\
Orb-v3, + Hessian (30) + soft + curvature loss & 3 & 0.390\,$\pm$\,0.178 & 0.411\,$\pm$\,0.001 & 0.177\,$\pm$\,0.003 & 0.317\,$\pm$\,0.028 & 0.323\,$\pm$\,0.048 & 0.092 / 0.076 & 3.5 / 3.6 & 0 / 0 \\
\midrule
SevenNet, stock & -- & 0.353 & 0.508 & 0.956 & 0.459 & 0.569 & 0.290 / 0.289 & 19.4 / 18.3 & 1 / 1 \\
SevenNet, forces only & 3 & 0.414\,$\pm$\,0.004 & 0.611\,$\pm$\,0.000 & 0.217\,$\pm$\,0.001 & 0.204\,$\pm$\,0.001 & 0.362\,$\pm$\,0.001 & 0.128 / 0.142 & 5.1 / 6.6 & 2 / 2 \\
SevenNet, + Hessian (30) & 3 & 0.399\,$\pm$\,0.004 & 0.612\,$\pm$\,0.003 & 0.184\,$\pm$\,0.001 & 0.192\,$\pm$\,0.003 & 0.347\,$\pm$\,0.003 & 0.141 / 0.147 & 4.3 / 5.1 & 1 / 2 \\
SevenNet, + soft loss & 3 & 0.426\,$\pm$\,0.007 & 0.601\,$\pm$\,0.011 & 0.166\,$\pm$\,0.014 & 0.174\,$\pm$\,0.016 & 0.342\,$\pm$\,0.009 & 0.123 / 0.146 & 6.4 / 7.2 & 1.3 / 2 \\
SevenNet, + Hessian (30) + curvature loss & 3 & 0.426\,$\pm$\,0.000 & 0.376\,$\pm$\,0.013 & 0.217\,$\pm$\,0.006 & 0.218\,$\pm$\,0.003 & 0.309\,$\pm$\,0.005 & 0.137 / 0.130 & 5.4 / 4.9 & 1 / 0 \\
\bottomrule
\end{tabular}}
\end{table}

\begin{table}[t]
\centering
\caption{Leaving out one training structure. Each row gives results on a structure that the
fine-tuned models in that row never saw. Fine-tuned models are trained on forces only. The 50\%
average is the mean of the stock and fine-tuned weights. Orb-v3 values are mean $\pm$ standard
deviation over three seeds and SevenNet values are one seed.}
\label{tab:heldout}
\resizebox{\textwidth}{!}{%
\begin{tabular}{lcccccccccc}
\toprule
 & \multicolumn{5}{c}{Drift (\AA) $\downarrow$} & \multicolumn{5}{c}{Force error (rel.) $\downarrow$} \\
\cmidrule(lr){2-6} \cmidrule(lr){7-11}
 & \multicolumn{3}{c}{Orb-v3} & \multicolumn{2}{c}{SevenNet} & \multicolumn{3}{c}{Orb-v3} & \multicolumn{2}{c}{SevenNet} \\
\cmidrule(lr){2-4} \cmidrule(lr){5-6} \cmidrule(lr){7-9} \cmidrule(lr){10-11}
Left out & Stock & Tuned & 50\% average & Stock & Tuned & Stock & Tuned & 50\% average & Stock & Tuned \\
\midrule
S05 & 0.521 & 0.880\,$\pm$\,0.005 & 0.868\,$\pm$\,0.003 & 0.578 & 0.438 & 0.198 & 0.062 & 0.105 & 0.252 & 0.077 \\
S07 & 0.559 & 0.825\,$\pm$\,0.002 & 0.845\,$\pm$\,0.001 & 0.714 & 0.363 & 0.247 & 0.168 & 0.173 & 0.333 & 0.160 \\
S14 & 0.157 & 0.217\,$\pm$\,0.003 & 0.139\,$\pm$\,0.003 & 0.259 & 0.181 & 0.142 & 0.066 & 0.088 & 0.182 & 0.053 \\
VB & 0.137 & 0.107\,$\pm$\,0.004 & 0.096\,$\pm$\,0.001 & 0.369 & 0.583 & 0.118 & 0.052 & 0.064 & 0.178 & 0.054 \\
\bottomrule
\end{tabular}}
\end{table}

\begin{figure}[t]
\centering
\includegraphics[width=0.72\textwidth]{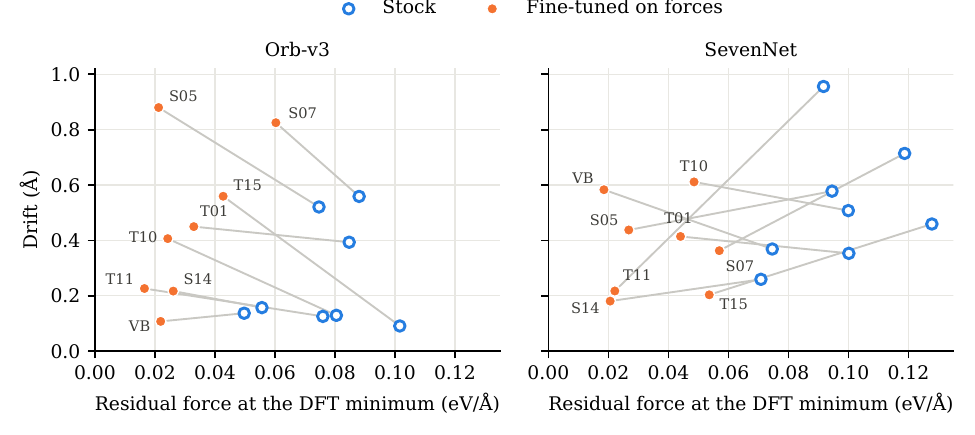}
\caption{Lower force error does not mean smaller drift. Each line joins the stock and the
fine-tuned model for one of the eight unseen structures. T01 to T15 are the test structures, and
S05 to VB are training structures that were left out in turn. The residual force falls in every
case. Drift rises on seven of eight structures for Orb-v3 and on three of eight for SevenNet.
Fine-tuned points are means over three seeds, except for S05 to VB with SevenNet, which are one
seed.}
\label{fig:unseen}
\end{figure}

Fine-tuning on forces lowers the force and frequency errors of both models (Table~\ref{tab:main}). For Orb-v3
the relative force error falls from 0.244 to 0.095 on T01 and from 0.233 to 0.071 on T10. The
mean frequency error falls from about 14 to between 3 and 4~cm$^{-1}$. SevenNet improves by a
factor of two in force error and about three to four in frequency error. Both fine-tuned models have
lower force and frequency errors than all five stock models we tested (Table~\ref{tab:stock}).
The structures left out of training agree. Their force error falls by a factor of 1.5 to 3.4 for
both models (Table~\ref{tab:heldout}).

Drift does not follow (Figure~\ref{fig:unseen}). On the four test structures, fine-tuned Orb-v3
ends further from the DFT minimum than stock Orb-v3 every time. The change is large on
T10 (0.129 to 0.406~\AA) and T15 (0.091 to 0.560~\AA) and small on T01 (0.393 to 0.450~\AA). On the
structures left out of training, drift rises on S05, S07, and S14 and falls on VB. Over all eight,
the mean rises from 0.264 to 0.459~\AA\ (paired $t$-test, $p = 0.016$). The eight are related
structures and the left-out models share training data, so this test is only a rough guide. The
spread over seeds is at most 0.010~\AA, much smaller than the rises.

SevenNet behaves differently. It drifts further on T01, T10, and VB and less on the other five, and
its mean falls from 0.525 to 0.376~\AA. The largest gain is on T11, where stock SevenNet
drifts by 0.956~\AA. Neither result could be read off the force error, which falls in every
case for both models.

SevenNet also gains unstable modes. DFT has none at the minimum of T01 or T10. Stock
SevenNet has one on each, and the fine-tuned model has two on each. Along such a mode the
model has a maximum where DFT has a minimum, so the structure moves away even if the force at
the DFT minimum is very small.

\begin{figure}[t]
\centering
\includegraphics[width=0.75\textwidth]{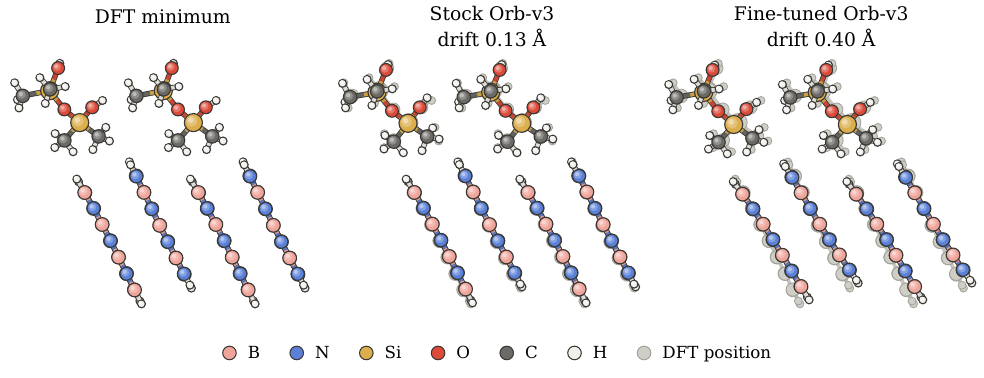}
\caption{T10 at its DFT minimum and after relaxing with stock and fine-tuned Orb-v3 (forces only,
one seed). Grey atoms mark the DFT positions. The view is along the shortest cell vector and shows
two repeats of the cell. The siloxane is at the top and the boron nitride sheets are below it.}
\label{fig:structure}
\end{figure}

Figure~\ref{fig:structure} shows what drift means for the atoms of T10. With stock Orb-v3 the
structure barely moves. With the fine-tuned model, most of the motion is the polymer and the
boron nitride shifting and tilting relative to each other.

Errors in the training labels explain only part of this result. The $\Gamma$-point labels of one
training structure, S07, have a much larger error along soft modes than the others
(Section~\ref{sec:limitations}). When Orb-v3 is trained without S07, its force error is almost
unchanged and its mean drift on the test structures is 0.352~\AA. This is lower than with S07
(0.411~\AA) but still well above the stock value (0.185~\AA), and drift is still larger than stock
on T10, T11, and T15.

\subsection{The stopping limit matters}
\label{sec:res-limit}

\begin{table}[t]
\centering
\caption{Drift in \AA\ of the same relaxations at two stopping limits on the largest atomic force.
Fine-tuned rows are means over three seeds.}
\label{tab:limits}
\resizebox{\textwidth}{!}{%
\begin{tabular}{lcccccccccc}
\toprule
 & \multicolumn{5}{c}{Stopped at 0.005~eV/\AA} & \multicolumn{5}{c}{Stopped at 0.00025~eV/\AA} \\
\cmidrule(lr){2-6} \cmidrule(lr){7-11}
Model & T01 & T10 & T11 & T15 & Mean & T01 & T10 & T11 & T15 & Mean \\
\midrule
Orb-v3, stock & 0.353 & 0.089 & 0.090 & 0.076 & 0.152 & 0.393 & 0.129 & 0.126 & 0.091 & 0.185 \\
Orb-v3, forces only & 0.163 & 0.297 & 0.179 & 0.537 & 0.294 & 0.450 & 0.406 & 0.226 & 0.560 & 0.411 \\
Orb-v3, + Hessian (1) + soft loss & 0.102 & 0.309 & 0.074 & 0.441 & 0.232 & 0.524 & 0.401 & 0.161 & 0.448 & 0.383 \\
\midrule
SevenNet, stock & 0.345 & 0.373 & 0.146 & 0.447 & 0.328 & 0.353 & 0.508 & 0.956 & 0.459 & 0.569 \\
SevenNet, forces only & 0.390 & 0.566 & 0.194 & 0.194 & 0.336 & 0.414 & 0.611 & 0.217 & 0.204 & 0.362 \\
SevenNet, + Hessian (30) + curvature loss & 0.386 & 0.283 & 0.204 & 0.202 & 0.269 & 0.426 & 0.376 & 0.217 & 0.218 & 0.309 \\
\bottomrule
\end{tabular}}
\end{table}

Soft modes have small forces even far from the minimum, so a relaxation can stop long before it
is finished. Table~\ref{tab:limits} gives the drift of the same relaxations at 0.005~eV/\AA, which
is already ten times tighter than the ASE default, and at 0.00025~eV/\AA. Fine-tuned Orb-v3 on T01
has moved by 0.163~\AA\ at the first limit and by 0.450~\AA\ at the second. At the looser limit it
looks better than stock on this structure, and at the tighter limit it does not. Stock SevenNet on
T11 moves from 0.146 to 0.956~\AA, which reverses its comparison with the fine-tuned model.

The effect reaches our own conclusions about remedies. At 0.005~eV/\AA, Orb-v3 with the Hessian and
soft losses has a mean drift of 0.232~\AA, against 0.294~\AA\ for forces only. At the tighter limit
the two means are 0.383 and 0.411~\AA, and the first varies strongly between seeds
(Section~\ref{sec:res-soft}). T01 is the most sensitive structure. Several fine-tuned models slow
down near 0.2~\AA, where the largest force is already below 0.0005~eV/\AA, and then move on to
more than 0.4~\AA. We therefore give results for each structure and place little weight on small
differences on T01.

\subsection{A few soft modes carry nearly all of the drift}
\label{sec:res-modes}

\begin{figure}[H]
\centering
\includegraphics[width=0.75\textwidth]{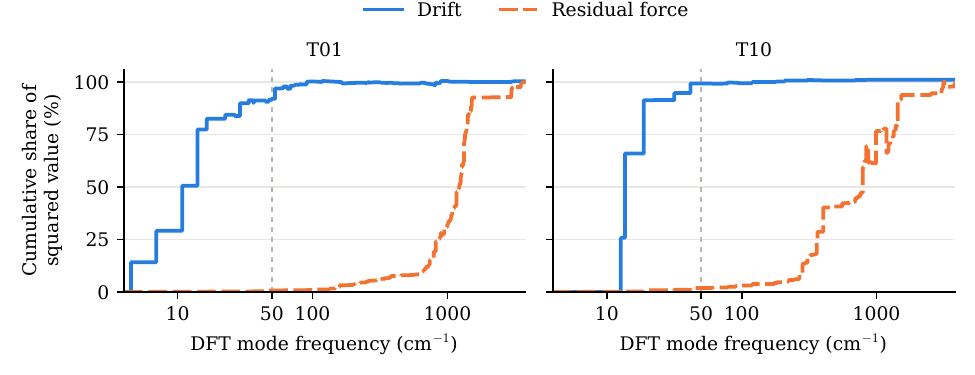}
\caption{Drift lies in soft modes, while force error sits in stiff modes. Modes are
added one at a time from softest to stiffest, and each curve shows the share of the
squared drift or squared residual force explained so far. At 50~cm$^{-1}$ (dashed line)
nearly all of the drift but almost none of the force error is accounted for. Results are
for Orb-v3 fine-tuned on forces, averaged over three seeds. Small dips appear because the
modes are not exactly orthogonal in Cartesian coordinates.}
\label{fig:modes}
\end{figure}

\begin{table}[t]
\centering
\caption{Residual force at the DFT minimum along soft modes (below 50~cm$^{-1}$) and stiff
modes (above 50~cm$^{-1}$) in eV/\AA, the share of squared drift that comes from the soft modes,
the harmonic estimate of the displacement, and the actual drift, both in \AA. Forces are
root-mean-square values per atom. Fine-tuned rows are means over three seeds. T01 has 14 soft
modes out of 390, and T10 has 7 out of 174.}
\label{tab:modes}
\resizebox{\textwidth}{!}{%
\begin{tabular}{lcccccccccc}
\toprule
 & \multicolumn{5}{c}{T01} & \multicolumn{5}{c}{T10} \\
\cmidrule(lr){2-6} \cmidrule(lr){7-11}
Model & Soft & Stiff & Soft share & Estimate & Drift & Soft & Stiff & Soft share & Estimate & Drift \\
\midrule
Orb-v3, stock & 0.0044 & 0.147 & 86\% & 0.11 & 0.39 & 0.0035 & 0.139 & 82\% & 0.15 & 0.13 \\
Orb-v3, forces only & 0.0049 & 0.057 & 92\% & 0.33 & 0.45 & 0.0058 & 0.042 & 99\% & 0.36 & 0.41 \\
Orb-v3, forces only, without S07 & 0.0041 & 0.057 & 97\% & 0.26 & 0.34 & 0.0056 & 0.040 & 99\% & 0.36 & 0.38 \\
Orb-v3, + Hessian (1) + soft loss & 0.0026 & 0.061 & 96\% & 0.18 & 0.52 & 0.0050 & 0.047 & 99\% & 0.27 & 0.40 \\
\midrule
SevenNet, stock & 0.0051 & 0.173 & 95\% & 0.45 & 0.35 & 0.0036 & 0.173 & 88\% & 0.17 & 0.51 \\
SevenNet, forces only & 0.0073 & 0.077 & 96\% & 0.54 & 0.41 & 0.0063 & 0.084 & 96\% & 0.46 & 0.61 \\
SevenNet, + Hessian (30) + curvature loss & 0.0068 & 0.082 & 97\% & 0.55 & 0.43 & 0.0043 & 0.078 & 94\% & 0.30 & 0.38 \\
\bottomrule
\end{tabular}}
\end{table}

Figure~\ref{fig:modes} shows how force error and drift are spread over the DFT modes for
fine-tuned Orb-v3. They sit at opposite ends of the spectrum. Modes below 50~cm$^{-1}$
hold less than 2\% of the squared residual force but 92\% of the squared drift on T01
and 99\% on T10. The same holds on the four structures left out of training, where soft modes
hold less than 2\% of the squared force and over 90\% of the squared drift
(Table~\ref{tab:heldmodes}).

Table~\ref{tab:modes} compares models before and after fine-tuning on T01 and T10. The residual
force above 50~cm$^{-1}$ falls by a factor of 2.1 to 3.3. Below 50~cm$^{-1}$ there is no such
improvement. It rises for both models on T10, for example from 0.0035 to 0.0058~eV/\AA\ for Orb-v3,
and it also rises for SevenNet on T01. For Orb-v3 on T01 it changes little. The training loss
barely registers this part of the error because it is so small.

The structures left out of training give a different picture. There the residual force of Orb-v3
falls by about half along soft modes too, for example from 0.0103 to 0.0043~eV/\AA\ on S05. The
harmonic estimate says that drift on S05 should then fall as well, from 0.39 to 0.17~\AA. It rises
from 0.52 to 0.88~\AA\ instead. On S07 and S14 the estimate also falls while drift rises. A smaller
force along soft modes at the DFT minimum is therefore no guarantee of a smaller drift. How far the
atoms move also depends on the shape of the model surface away from that point, which the
estimate does not see.

\subsection{Cancelling the soft force error removes most of the drift}
\label{sec:res-swap}

\begin{table}[H]
\centering
\caption{Drift in \AA\ after cancelling one part of the residual force. ``Soft part cancelled''
removes the force error along DFT modes below 50~cm$^{-1}$ and ``stiff part cancelled'' removes all
of the rest. The test needs a DFT Hessian, so T11 and T15 are not included. For S05, S07, S14, and VB
we use the model that was trained without that structure. Runs marked $>2$ were stopped when the drift
passed 2~\AA. Values with an error are mean $\pm$ standard deviation over seeds.}
\label{tab:swap}
\resizebox{\textwidth}{!}{%
\begin{tabular}{lccccc}
\toprule
Model & Structure & Seeds & Unchanged & Soft part cancelled & Stiff part cancelled \\
\midrule
Orb-v3, forces only & T10 & 3 & 0.406\,$\pm$\,0.004 & 0.038\,$\pm$\,0.000 & 0.402\,$\pm$\,0.005 \\
 & T01 & 3 & 0.450\,$\pm$\,0.010 & 0.113\,$\pm$\,0.004 & 0.225\,$\pm$\,0.003 \\
 & S14 & 1 & 0.220 & 0.020 & 0.250 \\
 & VB & 1 & 0.105 & 0.023 & 0.108 \\
 & S05 & 1 & 0.880 & $>2$ & $>2$ \\
 & S07 & 1 & 0.824 & $>2$ & $>2$ \\
\midrule
Orb-v3, stock & T10 & -- & 0.129 & 0.069 & 0.107 \\
 & T01 & -- & 0.393 & $>2$ & $>2$ \\
\midrule
SevenNet, stock & T10 & -- & 0.508 & 0.153 & 0.487 \\
 & T01 & -- & 0.353 & $>2$ & $>2$ \\
\midrule
SevenNet, forces only & T10 & 2 & 0.612\,$\pm$\,0.000 & 0.872\,$\pm$\,0.000 & 0.551\,$\pm$\,0.001 \\
 & T01 & 2 & 0.412\,$\pm$\,0.000 & $>2$ & $>2$ \\
\midrule
SevenNet, + Hessian (30) + curvature loss & T10 & 1 & 0.361 & 0.086 & 0.290 \\
 & T01 & 1 & 0.426 & $>2$ & $>2$ \\
\bottomrule
\end{tabular}}
\end{table}

The analysis above shows where the drift lies but not what causes it. We test the cause by cancelling
one part of the residual force and relaxing again (Table~\ref{tab:swap}). For fine-tuned Orb-v3 on
T10, cancelling the soft part lowers drift from 0.406 to 0.038~\AA. Cancelling the stiff part, which
is about seven times larger, leaves it at 0.402~\AA. The result is the same for all three seeds. On
T01, drift falls from 0.450 to 0.113~\AA\ for the soft part and to 0.225~\AA\ for the stiff part, so
there the stiff part matters as well. On S14 and VB, using models that never saw them, cancelling the
soft part removes 91\% and 78\% of the drift, and cancelling the stiff part does not reduce it.

SevenNet on T10 depends on its unstable modes. For the stock model, cancelling the soft part removes
most of the drift. For the model fine-tuned on forces, it makes drift worse, from 0.612 to
0.872~\AA. This model has two unstable modes there, so it can move away from the DFT minimum even
with no soft force on it. When the curvature loss removes those modes
(Section~\ref{sec:res-curvature}), cancelling the soft part removes most of the drift.

On some structures the test gives no answer. For fine-tuned Orb-v3 on S05 and S07, and for stock
Orb-v3 and all SevenNet models on T01, the atoms move more than 2~\AA\ whichever part we cancel, and
we stop the run. A likely reason is that the added force is only correct near the DFT minimum but
keeps acting after the atoms have moved away. We draw no conclusion from these cases. For fine-tuned
Orb-v3, the evidence that soft force errors cause drift therefore comes from four structures, T01,
T10, S14, and VB.

\subsection{The soft loss helps on some structures}
\label{sec:res-soft}

If drift is caused by force error along soft modes, a loss that weights those modes more
could reduce it. On the training structures it does so where drift is large. For Orb-v3, the
combination of force, Hessian, and soft losses lowers drift from 0.21 to 0.05~\AA\ on S05 and
from 0.82 to 0.10~\AA\ on S07, while S14 and VB get worse (Table~\ref{tab:train}, one
seed). The value for S07 depends on the step size of the relaxation
(Appendix~\ref{app:settings}).

On the test structures, which the model never saw, the soft loss helps less. Compared with training
on forces only, drift falls from 0.226 to 0.161~\AA\ on T11 and from 0.560 to 0.448~\AA\ on T15. On
T10 it stays about the same (0.406 and 0.401~\AA). On T01 it depends on the seed. Two seeds give about 0.26~\AA\ and the third gives
1.06~\AA. Without the Hessian loss, two of three seeds end near 1.2~\AA. On average, all four
structures remain above stock. The cost is a slightly higher force error (Table~\ref{tab:main}).

Two controls suggest that the gains on T11 and T15 come from the soft weighting. Giving the same
frames more weight without the Hessian leaves both unchanged (0.225 and 0.556~\AA), and so does
Hessian training alone (0.226 and 0.564~\AA). Hessian training does lower drift on T01, to
0.247~\AA.

On SevenNet the soft loss changes little. It gives small gains on T11 and T15 and none on T01
and T10. Both unstable modes on T10 remain.

\subsection{The curvature loss removes an unstable minimum}
\label{sec:res-curvature}

The soft loss acts on the force at frames near the minimum. It does not directly
penalise a model that curves the wrong way there, which is the problem SevenNet has on T10.
The curvature loss targets this. With it, both unstable modes of T10 disappear for all
three seeds, and drift on T10 falls from 0.611 to 0.376~\AA\ (Table~\ref{tab:main}). This is
below the stock value of 0.508~\AA.

It has to be combined with a large Hessian weight. Used alone, it raises the frequency
error to about 18~cm$^{-1}$, close to that of the stock model, because it constrains only
the soft modes (Table~\ref{tab:ablation}). Adding Hessian columns with weight 30 brings
the error back to about 5~cm$^{-1}$, and most of the gain on T10 remains.

The gain is limited to T10. Drift on T01, T11, and T15 changes by less than 0.02~\AA, and one
unstable mode remains on T01. On three of the four training structures the loss makes drift
worse. It rises from 0.43 to 1.28~\AA\ on S05, from 0.39 to 0.70~\AA\ on S07, and from 0.14 to
0.36~\AA\ on VB (Table~\ref{tab:train}, one seed). The curvature loss fixes the failure it was
designed for, but it does not make relaxed structures better in general.

The two losses do not simply add up. On SevenNet, adding the soft loss to the curvature
loss brings back an unstable mode on T10 and raises its drift to 0.52~\AA\ (one seed). On Orb-v3,
which has no unstable modes to remove, combining both losses with Hessian training lowers drift
on T15 from 0.560 to 0.317~\AA\ and leaves T10 unchanged.

\subsection{Weight averaging trades force accuracy for drift}
\label{sec:res-blend}

Averaging the weights of the stock and fine-tuned models gives intermediate behaviour
without further training (Table~\ref{tab:blend}). Our main comparison is the equal average of
stock Orb-v3 and the model trained with Hessian and soft losses. On T10, T11, and T15 it drifts
less than the fine-tuned model for every seed. On T01 it gives about 0.35~\AA\ for all three
seeds, while the fine-tuned model ranges from 0.25 to 1.06~\AA. Compared with stock, it drifts less on T01
and T11 and more on T10 and T15. Force error is 0.139 on T01 and 0.122 on T10, higher than after
fine-tuning but about half the stock error.

We can compare the equal average of stock and the forces-only model on all eight unseen
structures (Tables~\ref{tab:heldout} and~\ref{tab:blend}). It drifts less than the fine-tuned
model on seven of them, although on S05 and VB the difference is only about 0.01~\AA. It drifts less than
stock on only three. Its mean drift is 0.381~\AA, between the stock value of 0.264 and the
fine-tuned value of 0.459~\AA.

No remedy we tested is a reliable fix. No fine-tuned or averaged model in this study has lower
drift than its stock model on all four test structures.
\section{Limitations}
\label{sec:limitations}

\paragraph{One family of materials.}
All structures are interfaces between hexagonal boron nitride and a siloxane, and we test
on eight of them. \citet{tang2026deployment} report the same rise in displacement after
fine-tuning for other materials and models, which suggests that the effect is not special
to our system. Our explanation in terms of soft modes and our remedies have been tested
only here.

\paragraph{Limited evidence for the cause.}
The mode analysis needs a DFT Hessian, which we do not have for T11 and T15. The largest
increase in drift for Orb-v3 is on T15, so we cannot show directly that soft modes cause it.
The test that cancels part of the force error also gave no answer on S05 and S07.

\paragraph{Size of the effect in energy.}
We measure distance and not energy. A structure can move far along a soft mode at little
cost in energy, so a drift of 0.4~\AA\ may matter for some uses and not for others. We have
not computed DFT energies at the relaxed structures.

\paragraph{Loss weights.}
The weights of the soft and curvature losses and the floor of the soft loss were chosen from
trial runs that included results on the test structures, at the looser stopping limit
(Section~\ref{sec:losses}). The results for the remedies may therefore be optimistic on those
structures. The comparison between stock models and models fine-tuned on forces alone does not
depend on these weights.

\paragraph{Remedies we did not test.}
We do not compare against replay, layer freezing, low-rank updates, or training on energies,
and we choose checkpoints by force error. Any of these could change the drift.

\paragraph{Brillouin zone sampling of the training labels.}
Training forces use only the $\Gamma$ point, while the four test structures use denser meshes.
This mismatch cannot be the main reason for the rise in drift, because drift also rises on S05,
S07, and S14 when they are left out, where training and test labels use the same sampling. It may
partly explain why the soft-mode error falls on the left-out structures but not on T01 and T10.

We also projected the label error onto the modes of each training structure. Below 50~cm$^{-1}$ it
is at most 0.0011~eV/\AA\ for S05, S14, and VB, but 0.0075~eV/\AA\ for S07, which is as large as the
soft-mode error of the fine-tuned models. This may be why training without S07
lowers the drift of Orb-v3 (Section~\ref{sec:res-finetune}), but having less training data could also
be the reason.

\paragraph{Fixed cell.}
All relaxations keep the cell fixed. We do not know how the losses affect cell shape and
volume, where \citet{tang2026deployment} also find larger errors after fine-tuning.

\section{Conclusion}
\label{sec:conclusion}

Fine-tuning two foundation potentials on a small DFT dataset made their forces much more
accurate on eight structures they had not seen. For Orb-v3, the relaxed geometry still ended
further from DFT on seven of the eight. For SevenNet the outcome was mixed. Splitting the error
into vibrational modes shows how forces and structures can disagree. Force error is dominated by
stiff modes, while drift lies almost entirely along a few soft modes. Cancelling the small force
error along those soft modes removed most of the drift of fine-tuned Orb-v3 on the four structures
where the test gave an answer.

The two losses and the weight averaging each helped with a specific failure, but none was
reliable. We recommend that
fine-tuned potentials be tested by relaxing known DFT structures to a tight force limit, and not by
force error alone.

\bibliography{main}
\bibliographystyle{tmlr}

\appendix

\section{DFT and training settings}
\label{app:settings}

DFT calculations use fixed occupations. The self-consistency threshold is $10^{-10}$~Ry or
tighter, except for one early segment of the S07 relaxation, which uses $10^{-9}$~Ry.
Table~\ref{tab:settings} lists the training settings. Four path frames of S07 with a force above
5~eV/\AA\ are left out. In the leave-one-out runs, removing a
structure also removes its two validation frames, which leaves six.

Relaxations run in two stages. The first allows steps of up to 0.2~\AA\ and ends at
0.0005~eV/\AA. The second allows steps of up to 0.05~\AA\ and ends at 0.00025~eV/\AA. If the first stage fails to
settle, the second starts from the last point where the first had reached a force limit (0.005, 0.002, 0.001, or 0.0005~eV/\AA).
This happened mostly on T01. In one case the outcome depends on the step size. For Orb-v3 with
Hessian and soft losses on S07, the long steps of the first stage left the region near the minimum and stopped unfinished at 0.77~\AA, while the
second stage, starting from 0.06~\AA, settled at 0.10~\AA. We report the second value. The three-body part of D3 is slow to compute, so we
reuse it and recompute it once an atom has moved by 0.03 to 0.1~\AA, with the smallest value near the
end of a relaxation.

\begin{table}[H]
\centering
\caption{Training settings.}
\label{tab:settings}
\begin{tabular}{lcc}
\toprule
 & Orb-v3 & SevenNet \\
\midrule
Peak learning rate & $2 \times 10^{-5}$ & $2 \times 10^{-4}$ \\
Optimiser & \multicolumn{2}{c}{AdamW, no weight decay} \\
Schedule & \multicolumn{2}{c}{one-cycle, peak after 5\% of steps} \\
Steps & \multicolumn{2}{c}{2000} \\
Frames per step & \multicolumn{2}{c}{2} \\
Hessian columns per step, if used & \multicolumn{2}{c}{2} \\
Vibrational modes per step, if used & \multicolumn{2}{c}{2} \\
Gradient norm clipping & \multicolumn{2}{c}{1} \\
Checkpoint selection & \multicolumn{2}{c}{lowest validation force error, every 100 steps} \\
Training / validation frames & \multicolumn{2}{c}{1090 / 8} \\
\bottomrule
\end{tabular}
\end{table}

\section{Other settings}
\label{app:trials}

Table~\ref{tab:ablation} lists combinations of losses on SevenNet and Table~\ref{tab:trials} lists
further settings. Training Orb-v3 on the 72 training rattles and four relaxed geometries alone also drifts further than stock on T10, T11, and T15.
The three other settings of the soft loss keep a gain on T11 and T15 over forces only, while T01 varies from
0.219 to 1.180~\AA. For SevenNet, a learning rate of $2 \times 10^{-5}$ gives higher frequency
errors, and drift is again above the stock value on T01 and T10 and below it on T11 and T15.

\begin{table}[H]
\centering
\caption{Loss combinations on SevenNet. The number after each loss is its weight. Columns are as in Table~\ref{tab:main}.}
\label{tab:ablation}
\resizebox{\textwidth}{!}{%
\begin{tabular}{lccccccccc}
\toprule
 & & \multicolumn{5}{c}{Drift (\AA) $\downarrow$} & Force error & Freq.\ MAE & Unstable \\
\cmidrule(lr){3-7}
Model & Seeds & T01 & T10 & T11 & T15 & Mean & (rel.) & (cm$^{-1}$) & modes \\
\midrule
Curvature 0.1 & 1 & 0.410 & 0.310 & 0.223 & 0.246 & 0.297 & 0.146 / 0.138 & 18.0 / 17.4 & 1 / 0 \\
Curvature 0.03 & 1 & 0.434 & 0.397 & 0.224 & 0.251 & 0.326 & 0.132 / 0.139 & 11.2 / 11.4 & 1 / 0 \\
Curvature 0.1 + Hessian 30 & 3 & 0.426\,$\pm$\,0.000 & 0.376\,$\pm$\,0.013 & 0.217\,$\pm$\,0.006 & 0.218\,$\pm$\,0.003 & 0.309\,$\pm$\,0.005 & 0.137 / 0.130 & 5.4 / 4.9 & 1 / 0 \\
\quad floor 10 cm$^{-1}$ & 1 & 0.410 & 0.345 & 0.213 & 0.211 & 0.295 & 0.139 / 0.130 & 5.4 / 4.9 & 1 / 0 \\
\quad + soft loss, weight 2 & 1 & 0.430 & 0.518 & 0.370 & 0.282 & 0.400 & 0.139 / 0.131 & 5.4 / 5.2 & 1 / 1 \\
\quad + soft loss, weight 10 & 1 & 0.429 & 0.518 & 0.365 & 0.284 & 0.399 & 0.139 / 0.131 & 5.4 / 5.2 & 1 / 1 \\
\midrule
Hessian 1 & 1 & 0.416 & 0.616 & 0.213 & 0.203 & 0.362 & 0.129 / 0.141 & 4.4 / 5.8 & 2 / 2 \\
Hessian 30 & 3 & 0.399\,$\pm$\,0.004 & 0.612\,$\pm$\,0.003 & 0.184\,$\pm$\,0.001 & 0.192\,$\pm$\,0.003 & 0.347\,$\pm$\,0.003 & 0.141 / 0.147 & 4.3 / 5.1 & 1 / 2 \\
Hessian 1 + soft loss & 1 & 0.428 & 0.600 & 0.159 & 0.170 & 0.339 & 0.123 / 0.145 & 5.6 / 6.4 & 1 / 2 \\
\bottomrule
\end{tabular}}
\end{table}

\begin{table}[H]
\centering
\caption{Other settings we tried. Rows with three seeds repeat results from Table~\ref{tab:main} for reference. Columns are as in Table~\ref{tab:main}.}
\label{tab:trials}
\resizebox{\textwidth}{!}{%
\begin{tabular}{lccccccccc}
\toprule
 & & \multicolumn{5}{c}{Drift (\AA) $\downarrow$} & Force error & Freq.\ MAE & Unstable \\
\cmidrule(lr){3-7}
Model & Seeds & T01 & T10 & T11 & T15 & Mean & (rel.) & (cm$^{-1}$) & modes \\
\midrule
Orb-v3, forces only & 3 & 0.450\,$\pm$\,0.010 & 0.406\,$\pm$\,0.004 & 0.226\,$\pm$\,0.002 & 0.560\,$\pm$\,0.008 & 0.411\,$\pm$\,0.005 & 0.095 / 0.071 & 3.3 / 3.6 & 0 / 0 \\
Orb-v3, forces only, rattles and minima only & 1 & 0.313 & 0.384 & 0.208 & 0.501 & 0.351 & 0.101 / 0.088 & 5.8 / 7.5 & 0 / 0 \\
\midrule
Orb-v3, + soft loss, weight 10, floor 50 cm$^{-1}$ & 3 & 0.867\,$\pm$\,0.542 & 0.396\,$\pm$\,0.022 & 0.147\,$\pm$\,0.006 & 0.450\,$\pm$\,0.041 & 0.465\,$\pm$\,0.126 & 0.102 / 0.081 & 3.6 / 4.6 & 0 / 0 \\
Orb-v3, + soft loss, weight 1, floor 50 cm$^{-1}$ & 1 & 1.180 & 0.400 & 0.163 & 0.431 & 0.544 & 0.100 / 0.079 & 3.5 / 4.3 & 0 / 0 \\
Orb-v3, + soft loss, weight 10, floor 20 cm$^{-1}$ & 1 & 0.525 & 0.439 & 0.172 & 0.468 & 0.401 & 0.102 / 0.083 & 3.5 / 4.6 & 0 / 0 \\
Orb-v3, + soft loss, weight 10, floor 100 cm$^{-1}$ & 1 & 0.219 & 0.393 & 0.157 & 0.455 & 0.306 & 0.104 / 0.081 & 4.0 / 4.8 & 0 / 0 \\
\midrule
SevenNet, forces only & 3 & 0.414\,$\pm$\,0.004 & 0.611\,$\pm$\,0.000 & 0.217\,$\pm$\,0.001 & 0.204\,$\pm$\,0.001 & 0.362\,$\pm$\,0.001 & 0.128 / 0.142 & 5.1 / 6.6 & 2 / 2 \\
SevenNet, forces only, learning rate $2\times10^{-5}$ & 1 & 0.391 & 0.549 & 0.182 & 0.244 & 0.342 & 0.127 / 0.170 & 9.0 / 9.8 & 2 / 2 \\
SevenNet, + Hessian (1), learning rate $2\times10^{-5}$ & 1 & 0.390 & 0.550 & 0.179 & 0.248 & 0.342 & 0.127 / 0.170 & 6.7 / 8.5 & 2 / 2 \\
SevenNet, + soft loss, learning rate $2\times10^{-5}$ & 1 & 0.434 & 0.719 & 0.216 & 0.142 & 0.378 & 0.129 / 0.174 & 11.9 / 12.6 & 2 / 3 \\
\bottomrule
\end{tabular}}
\end{table}

\section{Further results}
\label{app:further}

\begin{table}[H]
\centering
\caption{Averaging the weights of stock and fine-tuned Orb-v3. The percentage is the share of the fine-tuned model. The 50\% average was chosen as the main comparison before evaluation. The 25\% and 75\% shares are single runs shown for reference. Columns are as in Table~\ref{tab:main}.}
\label{tab:blend}
\resizebox{\textwidth}{!}{%
\begin{tabular}{lccccccccc}
\toprule
 & & \multicolumn{5}{c}{Drift (\AA) $\downarrow$} & Force error & Freq.\ MAE & Unstable \\
\cmidrule(lr){3-7}
Model & Seeds & T01 & T10 & T11 & T15 & Mean & (rel.) & (cm$^{-1}$) & modes \\
\midrule
Orb-v3, stock & -- & 0.393 & 0.129 & 0.126 & 0.091 & 0.185 & 0.244 / 0.233 & 13.8 / 14.7 & 0 / 0 \\
\midrule
25\% forces only & 1 & 0.363 & 0.171 & 0.111 & 0.233 & 0.219 & 0.190 / 0.175 & 10.9 / 11.5 & 0 / 0 \\
50\% forces only & 3 & 0.310\,$\pm$\,0.006 & 0.237\,$\pm$\,0.001 & 0.143\,$\pm$\,0.002 & 0.412\,$\pm$\,0.006 & 0.275\,$\pm$\,0.003 & 0.142 / 0.124 & 8.1 / 8.4 & 0 / 0 \\
75\% forces only & 1 & 0.245 & 0.328 & 0.190 & 0.497 & 0.315 & 0.105 / 0.085 & 5.3 / 5.6 & 0 / 0 \\
100\% forces only & 3 & 0.450\,$\pm$\,0.010 & 0.406\,$\pm$\,0.004 & 0.226\,$\pm$\,0.002 & 0.560\,$\pm$\,0.008 & 0.411\,$\pm$\,0.005 & 0.095 / 0.071 & 3.3 / 3.6 & 0 / 0 \\
\midrule
25\% Hessian + soft & 1 & 0.370 & 0.172 & 0.093 & 0.198 & 0.208 & 0.188 / 0.173 & 10.8 / 11.5 & 0 / 0 \\
50\% Hessian + soft & 3 & 0.354\,$\pm$\,0.006 & 0.255\,$\pm$\,0.004 & 0.086\,$\pm$\,0.003 & 0.307\,$\pm$\,0.007 & 0.251\,$\pm$\,0.002 & 0.139 / 0.122 & 7.9 / 8.3 & 0 / 0 \\
75\% Hessian + soft & 1 & 0.256 & 0.336 & 0.102 & 0.393 & 0.272 & 0.107 / 0.086 & 5.2 / 5.5 & 0 / 0 \\
100\% Hessian + soft & 3 & 0.524\,$\pm$\,0.461 & 0.401\,$\pm$\,0.002 & 0.161\,$\pm$\,0.008 & 0.448\,$\pm$\,0.012 & 0.383\,$\pm$\,0.113 & 0.102 / 0.079 & 3.4 / 4.0 & 0 / 0 \\
\bottomrule
\end{tabular}}
\end{table}

Table~\ref{tab:stock} lists all stock models. Table~\ref{tab:train} gives drift on the training
structures. Table~\ref{tab:heldmodes} repeats the mode analysis on the structures left out of
training. Table~\ref{tab:static} gives the residual force on all four test structures and the
errors in curvature and third-order response. Table~\ref{tab:cutoffs} repeats the split of the
residual force for other cutoffs. On T10, and for SevenNet on T01, the soft part rises at every cutoff between 30 and
200~cm$^{-1}$. For Orb-v3 on T01 it rises below 50~cm$^{-1}$ and falls below 100 and 200~cm$^{-1}$.

\begin{table}[H]
\centering
\caption{Foundation models before fine-tuning. Drift is the RMS displacement of the atoms when the model relaxes the DFT minimum. Force error, frequency error and unstable modes are given for T01 / T10, the two test structures with a DFT Hessian.}
\label{tab:stock}
\resizebox{\textwidth}{!}{%
\begin{tabular}{lccccccccc}
\toprule
 & & \multicolumn{5}{c}{Drift (\AA) $\downarrow$} & Force error & Freq.\ MAE & Unstable \\
\cmidrule(lr){3-7}
Model & Seeds & T01 & T10 & T11 & T15 & Mean & (rel.) & (cm$^{-1}$) & modes \\
\midrule
Orb-v3 & -- & 0.393 & 0.129 & 0.126 & 0.091 & 0.185 & 0.244 / 0.233 & 13.8 / 14.7 & 0 / 0 \\
UMA-s-1.2.1 & -- & 0.439 & 0.089 & 0.739 & 0.075 & 0.336 & 0.241 / 0.250 & 14.7 / 15.4 & 0 / 0 \\
SevenNet-MF-ompa & -- & 0.353 & 0.508 & 0.956 & 0.459 & 0.569 & 0.290 / 0.289 & 19.4 / 18.3 & 1 / 1 \\
GRACE-2L-OMAT & -- & 0.737 & 0.539 & 0.695 & 1.088 & 0.765 & 0.285 / 0.297 & 24.8 / 24.2 & 3 / 2 \\
MACE-OMAT-0 & -- & 2.045 & 1.822 & 1.793 & 1.281 & 1.735 & 0.329 / 0.307 & 14.9 / 17.9 & 4 / 1 \\
\bottomrule
\end{tabular}}
\end{table}

\begin{table}[H]
\centering
\caption{Drift in \AA\ on the four training structures, for models trained on all four (one
seed). The Orb-v3 value marked with a star depends on the step size (Appendix~\ref{app:settings}).}
\label{tab:train}
\begin{tabular}{lcccc}
\toprule
Model & S05 & S07 & S14 & VB \\
\midrule
Orb-v3, stock & 0.522 & 0.559 & 0.157 & 0.137 \\
Orb-v3, forces only & 0.208 & 0.818 & 0.166 & 0.050 \\
Orb-v3, + Hessian (1) + soft loss & 0.050 & 0.101$^\ast$ & 0.261 & 0.069 \\
\midrule
SevenNet, stock & 0.578 & 0.714 & 0.259 & 0.369 \\
SevenNet, forces only & 0.432 & 0.386 & 0.163 & 0.141 \\
SevenNet, + Hessian (30) + curvature loss & 1.281 & 0.697 & 0.152 & 0.355 \\
\bottomrule
\end{tabular}
\end{table}

\begin{table}[H]
\centering
\caption{The same analysis as in Table~\ref{tab:modes} for structures left out of training.
Fine-tuned models are trained on forces only, with three seeds for Orb-v3 and one for SevenNet.
Shares can exceed 100\% because the modes are not exactly orthogonal in Cartesian coordinates.}
\label{tab:heldmodes}
\resizebox{\textwidth}{!}{%
\begin{tabular}{llcccccccccc}
\toprule
 & & \multicolumn{5}{c}{Stock} & \multicolumn{5}{c}{Fine-tuned} \\
\cmidrule(lr){3-7} \cmidrule(lr){8-12}
Left out & Model & Soft & Stiff & Soft share & Estimate & Drift & Soft & Stiff & Soft share & Estimate & Drift \\
\midrule
S05 & Orb-v3 & 0.0103 & 0.129 & 95\% & 0.39 & 0.52 & 0.0043 & 0.036 & 91\% & 0.17 & 0.88 \\
S05 & SevenNet & 0.0139 & 0.163 & 89\% & 0.50 & 0.58 & 0.0040 & 0.046 & 80\% & 0.29 & 0.44 \\
S07 & Orb-v3 & 0.0111 & 0.152 & 98\% & 0.57 & 0.56 & 0.0047 & 0.104 & 95\% & 0.32 & 0.83 \\
S07 & SevenNet & 0.0126 & 0.205 & 99\% & 0.74 & 0.71 & 0.0046 & 0.099 & 98\% & 0.26 & 0.36 \\
S14 & Orb-v3 & 0.0044 & 0.097 & 95\% & 0.18 & 0.16 & 0.0022 & 0.045 & 105\% & 0.07 & 0.22 \\
S14 & SevenNet & 0.0046 & 0.123 & 91\% & 0.24 & 0.26 & 0.0026 & 0.036 & 97\% & 0.10 & 0.18 \\
VB & Orb-v3 & 0.0029 & 0.086 & 93\% & 0.10 & 0.14 & 0.0016 & 0.038 & 100\% & 0.04 & 0.11 \\
VB & SevenNet & 0.0045 & 0.129 & 81\% & 0.21 & 0.37 & 0.0015 & 0.032 & 100\% & 0.15 & 0.58 \\
\bottomrule
\end{tabular}}
\end{table}

\begin{table}[H]
\centering
\caption{Further static measures. The residual force is the root-mean-square force component at the DFT minimum, where DFT gives zero. Hessian and third-order errors are root-mean-square errors divided by the root-mean-square DFT value, for T01 / T10. Fine-tuned rows are means over three seeds.}
\label{tab:static}
\resizebox{\textwidth}{!}{%
\begin{tabular}{lcccccc}
\toprule
 & \multicolumn{4}{c}{Residual force (eV/\AA)} & Hessian & Third-order \\
\cmidrule(lr){2-5}
Model & T01 & T10 & T11 & T15 & error & error \\
\midrule
Orb-v3, stock & 0.085 & 0.080 & 0.076 & 0.102 & 0.033 / 0.034 & 0.057 / 0.056 \\
Orb-v3, forces only & 0.033 & 0.024 & 0.017 & 0.043 & 0.015 / 0.017 & 0.024 / 0.022 \\
Orb-v3, + Hessian (1) & 0.033 & 0.024 & 0.016 & 0.045 & 0.014 / 0.015 & 0.024 / 0.020 \\
Orb-v3, + Hessian (1) + soft loss & 0.036 & 0.027 & 0.017 & 0.043 & 0.014 / 0.016 & 0.026 / 0.022 \\
\midrule
SevenNet, stock & 0.100 & 0.100 & 0.092 & 0.128 & 0.049 / 0.043 & 0.085 / 0.084 \\
SevenNet, forces only & 0.044 & 0.049 & 0.022 & 0.054 & 0.023 / 0.026 & 0.045 / 0.052 \\
SevenNet, + Hessian (30) & 0.049 & 0.051 & 0.021 & 0.058 & 0.016 / 0.016 & 0.040 / 0.043 \\
SevenNet, + Hessian (30) + curvature loss & 0.047 & 0.045 & 0.016 & 0.061 & 0.018 / 0.017 & 0.045 / 0.049 \\
\bottomrule
\end{tabular}}
\end{table}

\begin{table}[H]
\centering
\caption{Residual force carried by modes below different cutoffs, as root-mean-square values per atom in eV/\AA. Fine-tuned rows are means over three seeds.}
\label{tab:cutoffs}
\begin{tabular}{lcccccccc}
\toprule
 & \multicolumn{4}{c}{T01, modes below (cm$^{-1}$)} & \multicolumn{4}{c}{T10, modes below (cm$^{-1}$)} \\
\cmidrule(lr){2-5} \cmidrule(lr){6-9}
Model & 30 & 50 & 100 & 200 & 30 & 50 & 100 & 200 \\
\midrule
Orb-v3, stock & 0.0014 & 0.0044 & 0.0070 & 0.0138 & 0.0010 & 0.0035 & 0.0050 & 0.0082 \\
Orb-v3, forces only & 0.0027 & 0.0049 & 0.0056 & 0.0108 & 0.0037 & 0.0058 & 0.0073 & 0.0090 \\
Orb-v3, forces only, without S07 & 0.0022 & 0.0041 & 0.0048 & 0.0076 & 0.0037 & 0.0056 & 0.0071 & 0.0087 \\
\midrule
SevenNet, stock & 0.0036 & 0.0051 & 0.0067 & 0.0119 & 0.0007 & 0.0036 & 0.0060 & 0.0113 \\
SevenNet, forces only & 0.0057 & 0.0073 & 0.0090 & 0.0210 & 0.0043 & 0.0063 & 0.0087 & 0.0130 \\
\bottomrule
\end{tabular}
\end{table}

\end{document}